\documentclass[prl,twocolumn,showpacs,floatfix,amsmath,nofootinbib,amssymb,floatfix]{revtex4}
\usepackage{graphicx,color,dcolumn,booktabs,bm}
\usepackage{longtable,lscape}
\usepackage{txfonts}
\usepackage{overpic}
\usepackage{amssymb}
\usepackage{indentfirst}
\usepackage{feynmf}   
\usepackage{slashed}  
\usepackage{cases}
\usepackage{color}
\usepackage{multirow}
\usepackage{epstopdf}
\usepackage{float}
\usepackage{graphicx,color,dcolumn,booktabs,bm}
\usepackage[hang,flushmargin]{footmisc} 
\usepackage[colorlinks, citecolor=blue,anchorcolor=red,menucolor=red, linkcolor=red,filecolor=red,runcolor=red,urlcolor=blue,frenchlinks=red]{hyperref}

\graphicspath{{Figures/}} %

\begin{document}

\title{Resolving the Two-Pole Puzzle through Transverse-Mass Distributions: The Case of $\Lambda(1405)$}

\author{Yin Huang$^{1}$}\email{huangy2019@swjtu.edu.cn}
\author{Xurong Chen$^{2,3,4,5}$} \email{xchen@impcas.ac.cn}
\affiliation{$^{1}$School of Physical Science and Technology, Southwest Jiaotong University, Chengdu 610031,China}
\affiliation{$^{2}$Southern Center for Nuclear-Science Theory (SCNT), Institute of Modern Physics, Chinese Academy of Sciences, Huizhou 516000, China}
\affiliation{$^{3}$Institute of Modern Physics, Chinese Academy of Sciences, Lanzhou 730000, China }
\affiliation{$^{4}$School of Nuclear Science and Technology, University of Chinese Academy of Sciences, Beijing 100049, China}
\affiliation{$^{5}$State Key Laboratory of Heavy Ion Science and Technology, Institute of Modern Physics, Chinese Academy of Sciences, Lanzhou 730000, China}

\begin{abstract}
Whether the \(\Lambda(1405)\), \(K_1(1270)\), and \(D_0^*(2300)\) exhibit a two-pole structure remains an open question in hadron spectroscopy. The proximity of the poles and their large widths result in strong interference between the two states, posing challenges for both experimental resolution and theoretical interpretation. Taking the \(\Lambda(1405)\) as an example, we propose a model-independent kinematic method to probe its two-pole structure through the Jacobian peak in its \(\pi\Sigma\) decay, without relying on resonance widths. For the reaction \(\gamma p\to K^+\pi^0\Sigma^0\), we compare a Breit--Wigner parametrization with a dynamically generated \(\Lambda(1405)\) from the coupled-channel \(\bar{K}N\)-\(\pi\Sigma\) interaction. While the \(d\sigma/dM_T\) distributions provide limited discrimination between the two descriptions, the double-differential distributions \(d\sigma/(dM_{\pi\Sigma}\,dM_T)\) retain the characteristic kinematic features and can be tested against our model-independent prediction. This method offers a new kinematic approach to investigating the two-pole structure of the \(\Lambda(1405)\) and can be extended to other candidate two-pole states.
\end{abstract}

\maketitle
\textit{Introduction}--Two-pole structures have attracted considerable attention in hadron spectroscopy. Besides the $\Lambda(1405)$, they have been proposed
in other systems, including $K_1(1270)$ and $D_0^*(2300)$~\cite{Meissner:2020khl,Xie:2023cej,Albaladejo:2016lbb,Asokan:2022usm}. However, the close proximity
of the poles and their sizable widths make them difficult to resolve experimentally, while their theoretical interpretations remain debated. Here, we take the
extensively studied $\Lambda(1405)$ as an example and propose a model-independent method to probe its two-pole structure without relying on the resonance widths.

The $\Lambda(1405)$ was first observed as a resonance in the $\pi^{-}\Sigma^{+}$ spectrum below the $K^{-}p$ threshold~\cite{Dalitz:1960du,Dalitz:1959dn}.
Subsequent analyses have suggested a nearby pole associated with a possible $\Lambda(1380)$ state. The Particle Data Group (PDG)~\cite{ParticleDataGroup:2026mpi}
currently lists the $\Lambda(1380)$ as a two-star baryon with $J^P=1/2^{-}$ and $I=0$, although its mass and width remain poorly determined and its existence is
still debated. Evidence for the two-pole structure has emerged from various experimental studies. Measurements of kaonic hydrogen by SIDDHARTA~\cite{SIDDHARTA:2011dsy}
constrain the $\bar{K}N$ scattering lengths and favor scenarios accommodating two nearby poles. CLAS measurements of $\gamma p\to K^+\Sigma\pi$ revealed charge-dependent
line-shape distortions that are difficult to describe with a single pole~\cite{CLAS:2013rjt,CLAS:2014tbc}. Further evidence has been reported by BGOOD~\cite{BGOOD:2021sog},
GlueX~\cite{Wickramaarachchi:2022mhi}, and ALICE~\cite{ALICE:2022yyh}. Moreover, coupled-channel reanalyses of experimental data~\cite{Mai:2014xna,Roca:2013cca} and
CLAS electroproduction measurements~\cite{CLAS:2013zie} provide additional support for the two-pole scenario.

In contrast, other measurements appear consistent with a single-pole interpretation. Data from J-PARC reported in 2023 can be described within a single-pole
framework~\cite{J-PARCE31:2022plu}. In the reaction $p + p \to \Sigma^{\pm} + \pi^{\mp} + K^{+} + p$, the analysis by HADES Collaboration~\cite{HADES:2012csk}
identified the $\Lambda(1405)$ but found no evidence for the $\Lambda(1380)$ in the $\pi\Sigma$ invariant mass spectrum.  A later reanalysis confirmed that these
data remain compatible with a conventional single-pole description~\cite{Hassanvand:2017iif}. Earlier experiments likewise favored a single resonance near
$1405~\text{MeV}/c^2$, as indicated in $K^- p \to \pi\pi\Sigma$~\cite{Alston:1961zzd}, $K^- d \to \pi^+\pi^- n$~\cite{Braun:1977wd}, and
$\pi^- p \to K^+ \pi \Sigma$~\cite{Thomas:1973uh}.

Theoretical studies of the $\Lambda(1405)$ pole structure remain controversial. The two-pole picture is supported by chiral unitary approaches~\cite{Roca:2013cca,Hyodo:2007jq,Jido:2003cb,Oset:2001cn,Oller:2000fj,Oset:1997it,Kaiser:1995eg,Magas:2005vu,Roca:2013av,Xie:2026hpp,Ikeda:2012au}, a tree-level effective
Lagrangian model~\cite{Nam:2017yeg}, and available lattice QCD calculations, including that of Ref.~\cite{BaryonScatteringBaSc:2023zvt}.  In contrast, several phenomenological
approaches favor a single-pole interpretation~\cite{Akaishi:2002bg,Yamazaki:2002uh,Dote:2003ac,Shevchenko:2011ce,Shevchenko:2012np,Marri:2021ymy}, which is also supported
by a model-independent analysis based on the uniformized Mittag-Leffler expansion~\cite{Yamada:2021cjo}. Moreover, both single- and double-pole descriptions can reproduce the
invariant-mass distributions of the $\gamma p\to K^+(\pi\Sigma)^0$ reaction with comparable quality~\cite{Wang:2020rsb,Nakamura:2013boa}, consistent with a comprehensive
partial-wave analysis of the available data based on the chiral unitary coupled-channel approach~\cite{Anisovich:2020lec}.

A major difficulty is the lack of direct observables that can unambiguously distinguish between the single- and two-pole scenarios of the $\Lambda(1405)$. Existing pole
extractions rely primarily on fits to experimental data within specific theoretical frameworks, which involve multiple parameters to describe the interactions and reaction
mechanisms and can lead to different physical interpretations~\cite{Wang:2020rsb,Nakamura:2013boa,Anisovich:2020lec}. More importantly, different treatments of coupled-channel
dynamics have been shown to yield different pole structures~\cite{Conde-Correa:2024qzh,Conde-Correa:2026ydx}. Whether such differences could also alter the conclusions of chiral
unitary approaches, most of which support the two-pole picture~\cite{Roca:2013cca,Hyodo:2007jq,Jido:2003cb,Oset:2001cn,Oller:2000fj,Oset:1997it,Kaiser:1995eg,Magas:2005vu,Roca:2013av,Xie:2026hpp},
remains an open question.   Although model  independent, the analysis in Ref.~\cite{Yamada:2021cjo} relies on specific assumptions regarding the analytic structure, channel selection,
uniformization scheme, and truncation of the expansion.

This motivates an experimentally accessible observable whose characteristic features can be directly identified without relying on any specific theoretical model~\cite{Roca:2013cca,Hyodo:2007jq,Jido:2003cb,Oset:2001cn,Oller:2000fj,Oset:1997it,Kaiser:1995eg,Magas:2005vu,Roca:2013av,Xie:2026hpp,Nam:2017yeg,Akaishi:2002bg,Yamazaki:2002uh,Dote:2003ac,
Shevchenko:2011ce,Shevchenko:2012np,Marri:2021ymy,Wang:2020rsb,Nakamura:2013boa,Anisovich:2020lec} or analysis method~\cite{Yamada:2021cjo}. Here, we propose that experiments measure the transverse-mass distribution at the resonance mass, as previously done in precision measurements of the $W$ boson~\cite{Smith:1983aa}.  It exhibits a Jacobian peak at the kinematic boundary, whose appearance depends solely
on the existence of the corresponding resonance and is independent of the underlying theoretical framework. Thus, if the $\Lambda(1405)$ has a two-pole structure, two distinct Jacobian
peaks are expected to emerge. This provides a direct and unambiguous signature for determining whether the $\Lambda(1405)$ exhibits a two-pole structure.

\begin{figure}[ht]
\begin{center}
\includegraphics[bb=50 610 850 710, clip, scale=0.50]{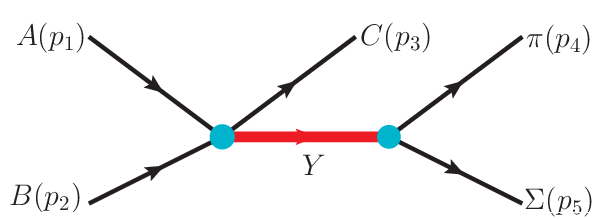}
\caption{Production of $Y(\equiv\Lambda(1380),\Lambda(1405))$ in the $AB \to C\pi\Sigma$ reaction. Here, $p_1$, $p_2$, $p_3$, $p_4$, and $p_5$ denote the four-momenta of the particles, respectively.}
\label{cc1}
\end{center}
\end{figure}

\emph{Our Strategy}--We now outline our analysis strategy, which is independent of any specific theoretical model and allows us to disentangle the two-pole structure of the $\Lambda(1405)$
in the presence of a possible $\Lambda(1380)$ state. Specifically, we consider the production of these states through the collision of two particles, $A$ and $B$, followed by their decay
into the $\pi\Sigma$ final state.  Representative reactions include $\gamma p \to K^+\pi^0\Sigma^0$~\cite{CLAS:2013rjt,CLAS:2014tbc}, $K^- p \to \pi\pi\Sigma$~\cite{Alston:1961zzd}, and $\pi^- p \to K^+\pi\Sigma$~\cite{Thomas:1973uh}.  The corresponding Feynman diagrams are shown in Fig.~\ref{cc1}, where $Y$ represents both $\Lambda(1405)$ and $\Lambda(1380)$ in the two-pole scenario.

The production cross section for this process can be written as~\cite{CLAS:2013rjt,Nakamura:2013boa}
\begin{align}
d\sigma = {\cal F}\int\sum_{s_i,s_f}|\mathcal{M}|^2
|\vec{\mathbf{p}}_3||\vec{\mathbf{q}}|
dM_{\pi\Sigma}d\Omega^*d\Omega,
\label{eq:cross_section}
\end{align}
where ${\cal F}=\frac{m_Bm_{\Sigma}}{2^9\pi^5\sqrt{s\left[(p_1\cdot p_2)^2-m_A^2m_B^2\right]}}$,
$W=\sqrt{s}$ is the total c.m. energy, and $m_A$ and $m_B$ are the masses of the initial-state particles. Here, $M_{\pi\Sigma}$ is the invariant mass of the $\pi\Sigma$ pair,
while $|\vec{\mathbf{p}}_3|$ and $\Omega$ ($|\vec{\mathbf{q}}|$ and $\Omega^*=(\theta,\phi)$) denote the momentum and solid angle of the outgoing $C$ in the initial c.m. frame
(the outgoing $\Sigma$ in the $\pi\Sigma$ rest frame). The reaction amplitude is denoted by $\mathcal{M}$, and $s_i$ ($s_f$) represents the initial (final) spin quantum numbers.
Following Ref.~\cite{Smith:1983aa}, we obtain
\begin{align}
\frac{d\sigma}{dM_{\pi\Sigma}du}
={\cal F}\int
\left|\frac{d\cos\theta}{du}\right|
\sum_{s_i,s_f}|\mathcal{M}|^2
|\vec{\mathbf{p}}_3||\vec{\mathbf{q}}|
d\Omega d\phi,
\label{eq:cross_section-2}
\end{align}
where $|\cdots|$ denotes the absolute value, and $u$ is defined as $u^2=\mathcal{M}_T^2/M_{\pi\Sigma}^2$, with $\mathcal{M}_T$ denoting the transverse mass and the mass of $Y$.
In the rest frame of $Y$, $u$ can be expressed as
\begin{align}
u=
\frac{
\sqrt{m_{\Sigma^0}^2+|\vec{\mathbf{q}}|^2\sin^2\theta}
+\sqrt{m_{\pi^0}^2+|\vec{\mathbf{q}}|^2\sin^2\theta}
}{\mathcal{M}_{\pi\Sigma}},
\label{eq4}
\end{align}
from which the Jacobian factor is obtained as
\begin{align}
\left|\frac{d\cos\theta}{du}\right|
&=
\left|
\frac{\mathcal{M}_{\pi\Sigma}}
{|\vec{\mathbf{q}}|^2\sqrt{1-\sin^2\theta}
\left(
\displaystyle\frac{1}{E_{4\perp}}
+\displaystyle\frac{1}{E_{5\perp}}
\right)}
\right|.
\label{eq3}
\end{align}
Here, $E_{4\perp}$ and $E_{5\perp}$ denote the transverse energies of the $\pi$ and $\Sigma$, respectively, satisfying $E_{i\perp}^2-p_{i\perp}^2=m_i^2$,
where $\vec{p}_{i\perp}=(p_{ix},p_{iy})$ is the transverse momentum of particle $i$.  The Jacobian factor diverges as $\theta\to\pi/2$, corresponding to
$u=1$ and $\mathcal{M}_T=\mathcal{M}_{\pi\Sigma}=m_Y$, where $m_Y$ denotes the mass of particle $Y$, giving rise to a Jacobian peak at the kinematic endpoint.

Since the calculation is performed in the $AB$ center-of-mass frame, the relation between $u$ and $\sin\theta$ becomes considerably more involved
due to the Lorentz boost between this frame and the $Y$ rest frame. A straightforward derivation yields~\cite{Huang:2026gml}
\begin{align}
A_2\sin^2\theta+A_1\sin\theta=A_0\label{eq4},
\end{align}
with
\begin{align}
 A_2&={\cal{A}}^2{\cal{M}}^2_{\pi\Sigma}(u^2+\eta^2\sin^2\phi+u^2\eta^2\cos^2\phi)\nonumber\\
 A_1&={\cal{M}}_{\pi\Sigma}(m^2_{\pi^0}-m^2_{\Sigma})(1-u^2)\mathcal{A}\beta\eta\cos\phi,\nonumber\\
 A_0&=\frac{1}{4}\{m^4_{\pi}+({\cal{M}}^2_{\pi\Sigma}u^2-m^2_{\Sigma})^2-2m^2_{\pi}\nonumber\\
 &\times(m^2_{\Sigma}+{\cal{M}}^2_{\pi\Sigma}u^2)
 +\eta^2[{\cal{M}}^4_{\pi\Sigma}u^2
 -2{\cal{M}}^2_{\pi\Sigma}\nonumber\\
 &\times(m^2_{\pi}+m^2_{\Sigma})
 -(m^2_{\pi}-m^2_{\Sigma})^2(u^2-2)]\}\nonumber,
\end{align}
where
$\mathcal{A}=\sqrt{\lambda(\mathcal{M}_{\pi\Sigma}^2,m_{\pi}^2,m_{\Sigma}^2)}/(2\mathcal{M}_{\pi\Sigma})$, and
$\lambda(\alpha,\tau,\kappa)=\alpha^2+\tau^2+\kappa^2-2\alpha\tau-2\alpha\kappa-2\tau\kappa$ is the K\"{a}ll\'{e}n function.
The parameters $\beta=\sqrt{p_\perp^2+M_{\pi\Sigma}^2}/M_{\pi\Sigma}$ and $\eta=\sqrt{\beta^2-1}=p_{\perp}/M_{\pi\Sigma}$
characterize the Lorentz boost along the $x$ axis, where $p_\perp$ is the transverse momentum of the $Y$ system.
In the massless limit, $m_{\pi}=m_{\Sigma}=0$, our result reduces to that obtained in Ref.~\cite{Smith:1983aa}.

Solving Eq.~\ref{eq4} for $\sin\theta$ in terms of $u$ allows us to evaluate the Jacobian
factor $|d\cos\theta/du|$ using Eq.~\ref{eq3},
\begin{align}
\left|\frac{d\cos\theta}{du}\right|
&=\left|\frac{\delta}{\sqrt{1-\delta^2}}
\frac{-(\delta^2A_2'+\delta{}A_1'-A_0')}
{2A_2\delta+A_1}\right|,
\label{eq6}
\end{align}
where $\delta=\sin\theta$ denotes the physical solution of the quadratic equation in Eq.~\ref{eq4}, and $A_2'$, $A_1'$, and $A_0'$ represent the first-order derivatives
of the coefficients $A_2$, $A_1$, and $A_0$ with respect to $u$, respectively.  As in the $Y$ rest frame, the Jacobian peak also appears at the kinematic endpoint, but 
here it remains finite. Substituting this factor into Eq.~(\ref{eq:cross_section-2}) allows us to calculate the Jacobian peak directly.  Setting ${\cal M}=1$ yields the 
model-independent kinematic distribution, while for the $\gamma p\to K^+\pi^0\Sigma^0$ reaction, we further compare the Breit--Wigner and dynamically generated descriptions 
of the $\Lambda(1380)$ and $\Lambda(1405)$ to investigate the resulting peak structures in a realistic reaction.

\begin{figure}[ht]
\begin{center}
\includegraphics[bb=20 5 850 350, clip, scale=0.36]{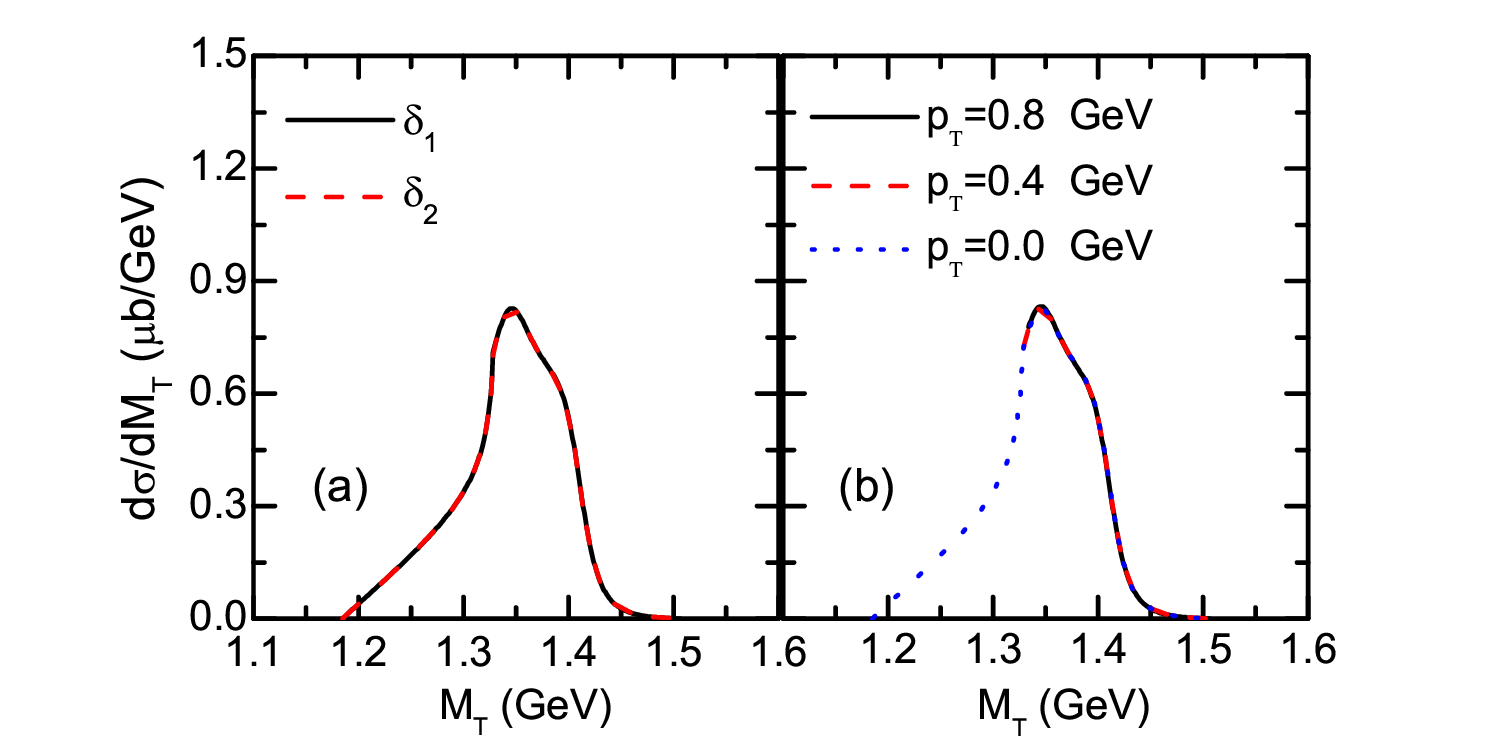}
\caption{The \(d\sigma/dM_T\) distributions for the \(\gamma p\to K^{+}\pi^0\Sigma^0\) reaction as functions of the transverse mass \(M_T\). (a) Results for the two
solutions of Eq.~\ref{eq4} at \(p_\perp=0\) GeV. The black solid curve corresponds to the larger solution, \(\delta_1\). (b) Results for \(p_\perp=0.0\), \(0.4\), and \(0.8\) GeV.}
\label{cc2}
\end{center}
\end{figure}

\emph{Results and Discussions}--We first present the results for $\mathrm{d}\sigma/\mathrm{d}u$, which cannot distinguish between the two-pole structure but serve as a
starting point for our subsequent analysis.  Since the Jacobian factor depends on $\sin\theta$, two solutions, $\delta_1$ and $\delta_2$, are obtained, with $\delta_1$ being the
larger one. As can be seen from Eq.~\ref{eq4}, these solutions depend on the angular variable $\phi$, the transverse momentum $p_\perp$, and the $\pi\Sigma$ invariant
mass $\mathcal{M}_{\pi\Sigma}$. Consequently, determining which solution lies in the physical region is rather complicated. We therefore do not pursue this issue further
here, as both solutions make identical contributions to the results. To demonstrate this, we present the $d\sigma/du$ distribution in Fig.~\ref{cc2}(a), where it is
expressed in terms of the transverse mass $M_T$ as $d\sigma/dM_T$. As shown in the figure, the distributions obtained from the two solutions are identical.

The results in Fig.~\ref{cc2}(a) are obtained with $p_\perp=0$ and a center-of-mass energy of $W=2.0$ GeV.  Although $p_\perp$ should, in principle, be determined by fitting
to experimental data, we do not perform  such a fit here because it has little effect on the distribution apart from shifting its lower endpoint. As shown in Fig.~\ref{cc2}(b),
the endpoint moves from 1.185 GeV to 1.329 GeV and 1.334 GeV as $p_\perp$ increases from 0.0 GeV to 0.4 GeV and 0.8 GeV, respectively.

\begin{figure}[ht]
\begin{center}
\includegraphics[bb=10 10 850 350, clip, scale=0.36]{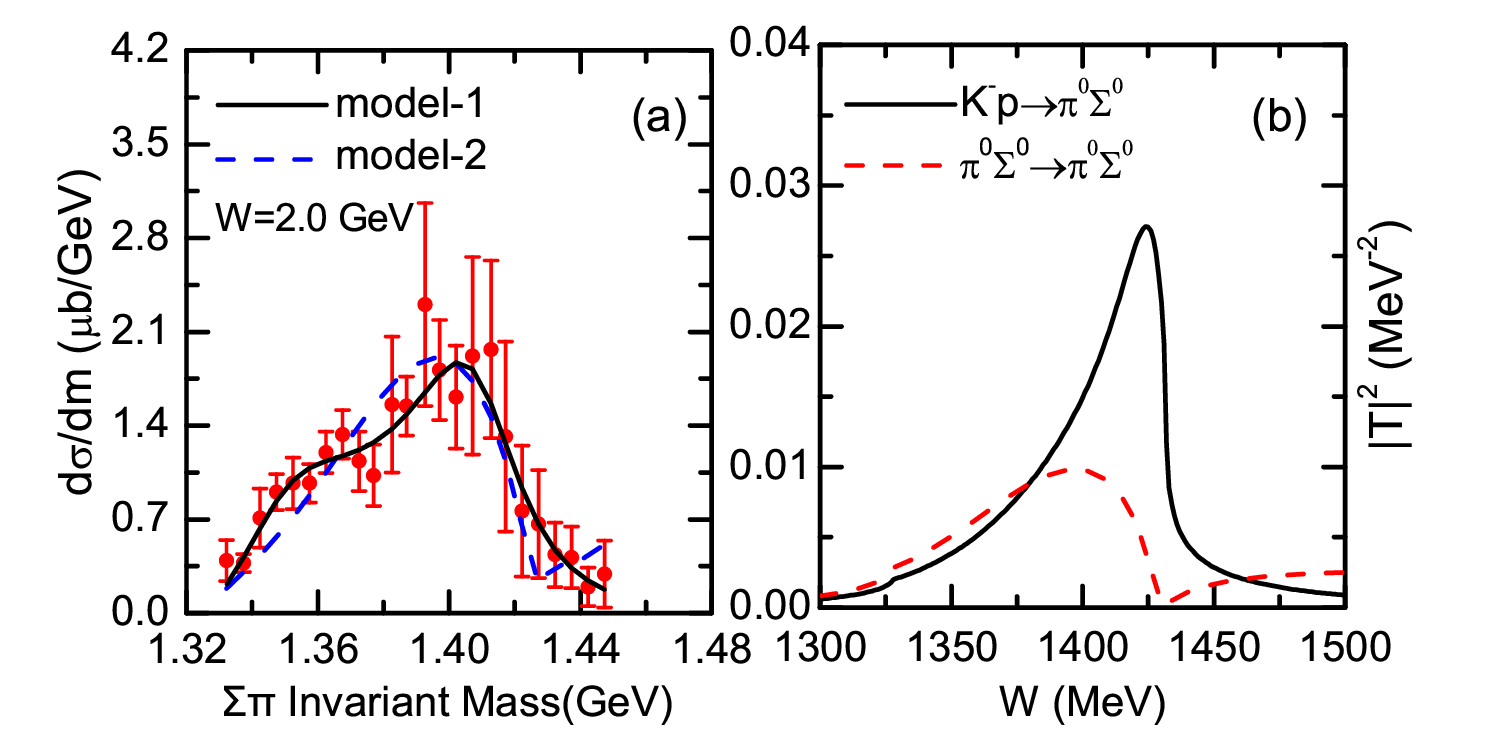}
\caption{(a) The fitted differential cross section for the reaction $\gamma p\to K^{+}\pi^0\Sigma^0$ as a function of the invariant mass of the final-state $\pi^0\Sigma^0$ system at a
center-of-mass energy of $W=2.0$ GeV~\cite{CLAS:2013rjt}. In Model 1, both $\Lambda(1405)$ and $\Lambda(1380)$ are treated as Breit--Wigner resonances, whereas in Model 2, they are dynamically generated
states. (b) Modulus squared of the $I=0$ meson-baryon unitarized amplitudes
$T^{I=0}_{\bar{K}N,\pi\Sigma}$ (solid line) and
$T^{I=0}_{\pi\Sigma,\pi\Sigma}$ (dashed line).}\label{cc3}
\end{center}
\end{figure}

These distributions are model dependent, as they rely on the choice of reaction amplitude, which differs depending on whether the $Y$ states are treated as dynamically generated
states or Breit--Wigner resonances. Following Refs.~\cite{Roca:2013av,CLAS:2013rjt}, which showed that the available data for the \(\gamma p\to K^{+}\pi^0\Sigma^0\) reaction can
be described by treating the \(\Lambda(1405)\) and \(\Lambda(1380)\) as two Breit--Wigner resonances, we adopt the following parametrization of the \(\gamma p\to K^{+}\pi^0\Sigma^0\)
reaction amplitude to obtain the results shown in Fig.~\ref{cc2}:
\begin{align}
{\cal M}
=\frac{{\cal C}_1}{{\cal M}_{\pi^+\Sigma^-}-m_1^2+im_1\Gamma_1}
+\frac{{\cal C}_2}{{\cal M}_{\pi^+\Sigma^-}-m_2^2+im_2\Gamma_2},\label{eq7}
\end{align}
where $m_{1,2}$ and $\Gamma_{1,2}$ are the masses and constant widths of the $\Lambda(1405)$ and $\Lambda(1380)$, respectively, and ${\cal C}_{1,2}$ are energy-dependent coefficients.
The resonance parameters are determined by fitting the experimental invariant-mass distribution of the $\pi^0\Sigma^0$ system in the $\gamma p\to K^{+}\pi^0\Sigma^0$ reaction at
$W=2.0$ GeV~\cite{CLAS:2013rjt}.  The fit shown in Fig.~\ref{cc3}(a) gives \(\chi^2/\mathrm{dof}=0.405\), with \(m_1=1409.086\) MeV, \(\Gamma_1=41.768\) MeV, and \({\cal C}_1=-1.063~\mathrm{GeV}^2\)
for the \(\Lambda(1405)\), and \(m_2=1344.309\) MeV, \(\Gamma_2=46.177\) MeV, and \({\cal C}_2=0.966~\mathrm{GeV}^2\) for the \(\Lambda(1380)\).

As shown in Fig.~\ref{cc2}, the two states are difficult to distinguish, and essentially the same result is obtained when both the $\Lambda(1405)$ and $\Lambda(1380)$ are treated as
dynamically generated states.  Within the chiral unitary framework of Refs.~\cite{Roca:2013cca,Roca:2013av}, where the \(\Lambda(1405)\) and \(\Lambda(1380)\) emerge dynamically from
the coupled \(\bar{K}N\) and \(\pi\Sigma\) channels, the amplitude for the \(\gamma p\to K^+\pi^0\Sigma^0\) reaction can be expressed as
\begin{equation}
{\cal M}
=b(\sqrt{s})G_{\pi\Sigma}T^{I=0}_{\pi\Sigma,\pi\Sigma}
+c(\sqrt{s})G_{\bar KN}T^{I=0}_{\bar KN,\pi\Sigma},
\label{eq8}
\end{equation}
where \(b(\sqrt{s})\) and \(c(\sqrt{s})\) are the production functions, which are treated as constants and determined by fitting to the experimental data. The resulting fit is shown
by the blue dashed curve in Fig.~\ref{cc3}(a), yielding \(b=0.0129~\mathrm{GeV}\) and \(c=0.00423~\mathrm{GeV}\), with \(\chi^2/\mathrm{dof}=1.305\). Here, \(G_i\) denotes the
meson-baryon loop function,
\begin{align}
G_i
=i\int\frac{d^4q}{(2\pi)^4}
\frac{M_i}{E_i(\boldsymbol q)}
\frac{1}{k^0+p^0-q^0-E_i(\boldsymbol q)+i\epsilon}
\frac{1}{q^2-m_i^2+i\epsilon},\nonumber
\end{align}
which is logarithmically divergent and therefore requires regularization. This is usually achieved either by introducing a three-momentum cutoff or by using dimensional regularization
with a subtraction constant \(\alpha_i\). In the present work, we employ dimensional regularization and adopt \(\alpha_{\bar{K}N}=-1.84\) and \(\alpha_{\pi\Sigma}=-2.0\), values also
used in Refs.~\cite{Oset:2001cn,Jido:2003cb}, where the \(\eta\Lambda\) and \(K\Xi\) channels are additionally included.  With these parameters, the scattering amplitudes
\(T^{I=0}_{\pi\Sigma,\pi\Sigma}\) and \(T^{I=0}_{\bar{K}N,\pi\Sigma}\) are obtained by solving the on-shell factorized Bethe--Salpeter equation, \(T=(1-VG)^{-1}V\), where the interaction
kernel \(V\) is taken from Ref.~\cite{Roca:2013av}, and are shown in Fig.~\ref{cc3}(b), with two poles found on the second Riemann sheet of the complex energy plane at
\(\sqrt{s_0}=1386.348-66.659i~\mathrm{MeV}\) and \(1433.776-13.186i~\mathrm{MeV}\).

\begin{figure}[ht]
\begin{center}
\includegraphics[bb=-70 10 850 340, clip, scale=0.40]{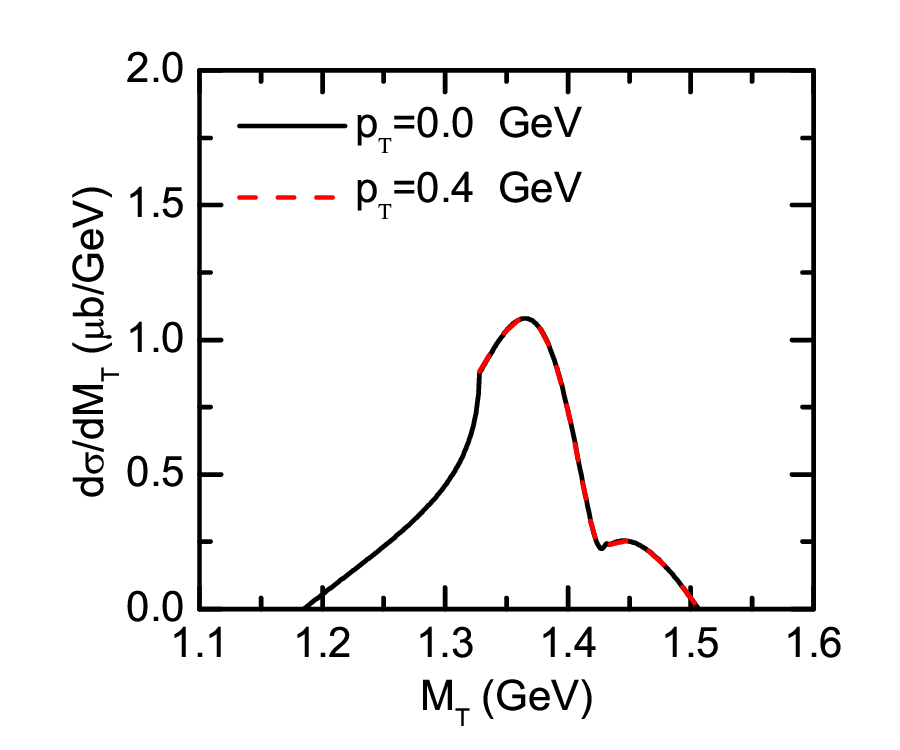}
\caption{The $d\sigma/dM_T$ distributions for the $\gamma p\to K^{+}\pi^0\Sigma^0$ reaction as functions of the transverse mass $M_T$, with the $\Lambda(1405)$ and $\Lambda(1380)$
treated as dynamically generated states from the $\bar{K}N-\pi\Sigma$ coupled-channel interactions.}
\label{cc4}
\end{center}
\end{figure}
Substituting Eq.~\ref{eq8} into Eq.~\ref{eq:cross_section-2} and integrating over the invariant mass $\mathcal{M}_{\pi\Sigma}$ in the range $[\mathcal{M}_T, W-m_{K^+}]$,
where the lower limit $\mathcal{M}_T$ corresponds to $u=1$, we obtain the transverse-mass distribution of the cross section for $W=2.0$ GeV, as shown in Fig.~\ref{cc4}.
The black solid and red dashed curves correspond to $p_T=0.0$ GeV and $0.4$ GeV, respectively. Similar to the results in Fig.~\ref{cc2}, varying $p_T$ has little effect
on the magnitude and shape of the distributions, but only changes their lower limits. As in Fig.~\ref{cc2}, the two-pole structure of the $\Lambda(1405)$ remains difficult
to resolve.

\begin{figure}[ht]
\begin{center}
\includegraphics[bb=40 0 850 340, clip, scale=0.39]{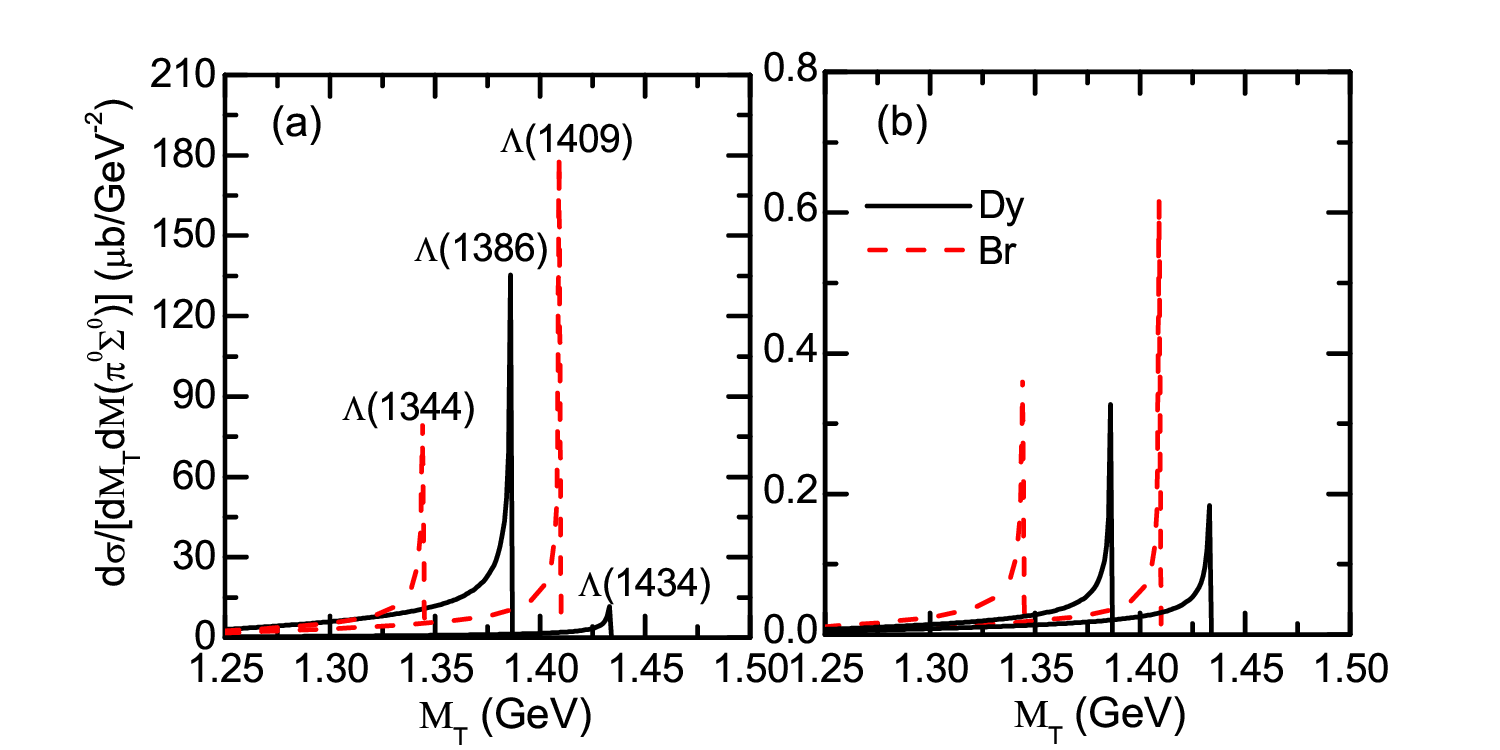}
\caption{Double-differential cross sections,
\(d\sigma/(dM_T\,d\mathcal{M}_{\pi\Sigma})\), as functions of \(M_T\)
at \(P_T=0\) and \(W=2.0~\mathrm{GeV}\).
Panel (a): Results obtained using the amplitude for
\(\gamma p\to K^+\pi^0\Sigma^0\). The black solid and red dashed curves
correspond to the dynamically generated (Dy) and Breit--Wigner scenarios (Br),
respectively. Panel (b): Model-independent results obtained by setting
\(\mathcal{M}=1\), with the same state masses as in panel (a).}\label{cc5}
\end{center}
\end{figure}

This difficulty can be attributed to the relatively large widths of the $\Lambda(1405)$ and $\Lambda(1380)$, which lead to substantial interference between the two states,
consistent with the currently available experimental $d\sigma/dM_{\pi\Sigma}$ distributions~\cite{CLAS:2013rjt}.  Moreover, integrating over \(M_{\pi\Sigma}\) to obtain the
transverse-mass distribution may obscure the distinct kinematic features associated with the two states. To overcome this difficulty, we investigate the double-differential
cross section $d\sigma/(dM_{\pi\Sigma}\,d\mathcal{M}_T)$.  Using the reaction amplitudes given by Eqs.~(\ref{eq7}) and (\ref{eq8}), with $M_{\pi\Sigma}$ fixed at the fitted
mass of either the $\Lambda(1405)$ or the $\Lambda(1380)$, we obtain the results shown in Fig.~\ref{cc5}.

As shown in Fig.~\ref{cc5}(a), distinct Jacobian peaks are observed at the masses of the $\Lambda(1405)$ and $\Lambda(1380)$ in both scenarios.   For the dynamically generated
states (black solid curves), the peaks are located at \(M_T=1.386\) and \(1.434~\mathrm{GeV}\), while for the Breit--Wigner resonances (red dashed curves), they appear at 
\(M_T=1.344\) and \(1.409~\mathrm{GeV}\). All these peaks occur at the kinematic endpoint \(u=1\), where \(\mathcal{M}_T=m_Y\). Consequently, their positions directly reflect 
the masses of the corresponding states.

More importantly, the positions of these Jacobian peaks are independent of the specific reaction amplitudes. This is demonstrated by the model-independent results in Fig.~\ref{cc5}(b),
obtained by setting \(\mathcal{M}=1\). As can be seen, the peaks remain at exactly the same positions as those in Fig.~\ref{cc5}(a), with only their heights being significantly affected
by the reaction amplitudes. Since the peak positions are determined solely by the masses of the corresponding states, they are also independent of the resonance widths and reaction
dynamics. These distinct Jacobian peaks may therefore provide a useful kinematic probe for identifying the two-pole structure of the \(\Lambda(1405)\), without being obscured by the
interference between the two states. This is in contrast to the \(d\sigma/dM_T\) distributions obtained in our previous analysis and the experimentally measured \(d\sigma/dM_{\pi\Sigma}\)
distributions, in which the two states are difficult to distinguish.

Although the result shown in Fig.~\ref{cc5}(b) is model-independent, the Jacobian peak is not universal and may disappear if the squared production amplitude $|{\cal M}|^2$ scales as
$\sqrt{1-\sin^2\theta}$, rather than following the forms adopted in Eqs.~(\ref{eq7}) and (\ref{eq8}). In this case, the differential cross section behaves as $d\sigma/d\cos\theta\propto\sqrt{1-\sin^2\theta}$
and consequently vanishes at $\theta=\pi/2$. This suggests that the angular dependence of the production cross section provides an important criterion for assessing the observability
of the Jacobian peak. However, the differential cross section with respect to the angle $\theta$ defined in our formalism has not yet been measured experimentally. Instead, existing
measurements are generally presented as functions of the angle between the outgoing particle $C$ and the incident particle in the overall center-of-mass frame (see Fig.~\ref{cc1}).
Examples include the $K^-p\to\pi^0\pi^0\Sigma^0$ reaction studied by the Crystal Ball Collaboration~\cite{CrystallBall:2004ovf} and the $\gamma p\to K^+\pi^0\Sigma^0$ reaction
investigated by the CLAS Collaboration~\cite{CLAS:2013rxx}. Future measurements of $d\sigma/d\cos\theta$ near $\theta=\pi/2$ could therefore provide a direct test of whether the
Jacobian peak survives.

\textit{Summary}--In this Letter, we proposed a model-independent kinematic method to probe the two-pole structure of the \(\Lambda(1405)\) through the Jacobian peak in its \(\pi\Sigma\)
decay, without relying on resonance widths. Using the reaction \(\gamma p\to K^+\pi^0\Sigma^0\) as an example, we examined both a Breit--Wigner parametrization and a dynamically
generated \(\Lambda(1405)\) arising from the coupled-channel \(\bar{K}N\)--\(\pi\Sigma\) interaction.

We showed that the single-differential \(d\sigma/dM_T\) distributions have limited sensitivity to the two-pole structure, as the large widths induce substantial interference and the
integration over \(M_{\pi\Sigma}\) smears the kinematic signatures of the individual states. In contrast, the double-differential distributions \(d\sigma/(dM_{\pi\Sigma}\,dM_T)\) can
retain two distinct Jacobian peaks at the kinematic endpoint \(u=1\), corresponding to \(M_T=m_Y\). The peak positions are determined solely by the masses of the states and are independent
of the reaction amplitude, resonance widths, and underlying dynamical description, as demonstrated by the model-independent calculation with \(\mathcal{M}=1\).  Our approach provides a
new kinematic avenue for investigating the two-pole structure of the \(\Lambda(1405)\) and can be extended to other candidate two-pole systems, including \(K_1(1270)\) and \(D_0^*(2300)\).
It is worth noting that whether the Jacobian peak disappears can be determined by measuring whether the differential cross section vanishes near \(\theta=\pi/2\).

It is important to emphasize that, in an experimental analysis, $M_{\pi\Sigma}$ must first be fixed at the mass of either the $\Lambda(1405)$ or the $\Lambda(1380)$, and the corresponding 
$\mathcal{M}_T$ distribution should then be measured. If Jacobian peaks are observed at both fixed invariant masses, this would indicate the presence of both states; if a peak is observed 
only at the $\Lambda(1405)$ mass, the results would instead support the presence of the $\Lambda(1405)$ alone. This method is independent of the specific reaction amplitude and, owing to 
the fixed-$M_{\pi\Sigma}$ analysis, is not affected by interference between the two states.

\section*{Acknowledgments}
Yin Huang is grateful to Eulogio Oset for useful discussions. This work was supported by the National Natural Science Foundation of China (Grant No. 12005177) and the Fundamental
Research Funds for the Central Universities (Grant No. 2682026ZTPY011).

\end{document}